\documentclass{ieeeaccess}
\usepackage{cite}
\usepackage{amsmath,amssymb,amsfonts}
\usepackage{algorithmic}
\usepackage{graphicx}
\usepackage{textcomp}
\usepackage{mathtools}
\usepackage{url}
\usepackage{bm}
\makeatletter
\AtBeginDocument{\DeclareMathVersion{bold}
\SetSymbolFont{operators}{bold}{T1}{times}{b}{n}
\SetSymbolFont{NewLetters}{bold}{T1}{times}{b}{it}
\SetMathAlphabet{\mathrm}{bold}{T1}{times}{b}{n}
\SetMathAlphabet{\mathit}{bold}{T1}{times}{b}{it}
\SetMathAlphabet{\mathbf}{bold}{T1}{times}{b}{n}
\SetMathAlphabet{\mathtt}{bold}{OT1}{pcr}{b}{n}
\SetSymbolFont{symbols}{bold}{OMS}{cmsy}{b}{n}
\renewcommand\boldmath{\@nomath\boldmath\mathversion{bold}}}
\makeatother

\def\BibTeX{{\rm B\kern-.05em{\sc i\kern-.025em b}\kern-.08em
    T\kern-.1667em\lower.7ex\hbox{E}\kern-.125emX}}

\begin{document}
\history{Date of publication xxxx 00, 0000, date of current version xxxx 00, 0000.}
\doi{10.1109/ACCESS.2024.0429000}

\title{Cumulant Generating Function Classifier with Laplacian Mollifying Kernel Function}
\author{\uppercase{Kaan Icer}\authorrefmark{1}, \IEEEmembership{Graduate Student Member, IEEE},
\uppercase{Steven M. Kay}\authorrefmark{2}, \IEEEmembership{Life Fellow, IEEE}, AND \uppercase{Kaushallya Adhikari},
\authorrefmark{3},
\IEEEmembership{Senior Member, IEEE}}

\address[1]{Department of Electrical, Computer and Biomedical Engineering, University of Rhode Island, Kingston, RI 02881, USA (e-mail: kaan.icer@uri.edu)}
\address[2]{Department of Electrical, Computer and Biomedical Engineering, University of Rhode Island, Kingston, RI 02881, USA (e-mail: skayy@uri.edu)}
\address[3]{Department of Electrical, Computer and Biomedical Engineering, University of Rhode Island, Kingston, RI 02881, USA (e-mail: kadhikari@uri.edu)}
\tfootnote{This work was supported in part by the U.S. Office of Naval Research under Grant N000142412129 and by the Air Force Office of Scientific Research under Grant FA9550-24-1-0108.}

\markboth
{Author \headeretal: Preparation of Papers for IEEE TRANSACTIONS and JOURNALS}
{Author \headeretal: Preparation of Papers for IEEE TRANSACTIONS and JOURNALS}

\corresp{Corresponding author: Kaan Icer (e-mail: kaan.icer@uri.edu).}

\begin{abstract}
In this work, we update the previously introduced cumulant generating function classifier (CGFC) with a new infinite-support mollifying kernel function, called the Laplacian probability density function (PDF). The original CGFC uses the Gaussian PDF as a mollifying kernel function to mollify training data, while we use the Laplacian PDF. We show that the CGFC with Laplacian mollifying kernel function also works for different types of datasets as well as the original CGFC. However, the optimization process for the classification while using the Laplacian mollifying kernel function requires constrained optimization unlike the original CGFC, because the tilting parameter in the cumulant generating function has a finite interval in order for cumulant generating function to exist under the Laplacian PDF. And this interval is directly influenced by the selected mollifying kernel variance.
\end{abstract}


\titlepgskip=-21pt

\maketitle

\section{Introduction}
\label{sec:introduction}
\PARstart{T}{he} non-parametric methods are widely used for tasks such as regression, hypothesis testing, and probability density estimation, since they do not make an assumption about the underlying distribution of the available data unlike the parametric methods. In addition, these methods play a significant role among many well-known machine learning classifiers~\cite{knn},~\cite{decision_tree},~\cite{svm}. The cumulant generating function classifier (CGFC) is also a non-parametric and data driven machine learning classifier that encapsulates training data information by using the cumulant generating function~\cite{cgfc},~\cite{ocean_paper}. It has several advantages; one is its easy employment on large dimensional datasets, without requiring any data reduction techniques. Therefore, CGFC is widely used for large dimensional and noisy data classification tasks such as image data, sonar data, and radar data classification~\cite{cgfc},~\cite{mollifying_icecet}.

In addition, CGFC has only one hyperparameter, that being, mollifying kernel variance, enabling a straightforward implementation and robustness, since the classifier will not be affected by too many hyperparameters~\cite{cgfc},~\cite{icecer}. 

The hyperparameter of the CGFC -mollifying kernel variance- is used as the variance of the mollifying kernel function. The mollifying kernel function is a function that ``smoothing'' the available data PDF, where the available data PDF can be considered as a sum of impulses. The mollifying kernel function in the original CGFC is a zero-mean Gaussian probability density function (PDF). This mollifying process is needed for data classification tasks in which the test sample is outside the convex hull generated by the training dataset~\cite{cgfc}. In other words, it is required to ensure the existence of the maximum likelihood estimator (MLE) of the tilting parameter in the cumulant generating function. Therefore, small variance values are usually preferred for the Gaussian mollifying kernel in CGFC to preserve the statistical structure of the training dataset. Then, the resulting PDF of the training data is called mollified empirical probability density function (MEPDF). 

In this work, the aim is to use different zero-mean and infinite-support mollifying kernel function other than the Gaussian. Hence, the zero mean Laplacian probability density function is found appropriate as the mollifying kernel function.
The term ``accuracy'' is used as the probability of correct classification throughout the paper. Since the original CGFC has already been extensively compared with many popular machine learning classifiers and its effectiveness has been established in~\cite{cgfc}, it is considered sufficient to compare the proposed CGFC with Laplacian mollifying kernel function only against the original CGFC.

Section~\ref{cgfc_original} summarizes the properties of the original CGFC, whereas Section~\ref{cgfc_any_kernel} demonstrates the applicability of the CGFC with any mollifying kernel function whose moment generating function exists and is differentiable where the function is defined. Section~\ref{cgf_laplacian} explains the theoretical background of the proposed CGFC with the Laplacian mollifying kernel function. Section~\ref{minimum_distance_propert_of_the_laplacian_cgfc} explains the minimum distance to convex hull property of the proposed CGFC. The experimental results for the original and proposed CGFC are presented in Section~\ref{results}. Finally, the contributions are summarized in Section~\ref{conclusions}.
\section{Review of Cumulant Generating Function Classifier}\label{cgfc_original}
The Gaussian mollifying kernel function with the mollifying kernel variance $\sigma^2$ for a dimension of ``$p$'' is defined as
\begin{equation}
    p_G(\mathbf{x})=\frac{1}{(2\pi\sigma^2)^{p/2}}\exp{\left(\frac{-1}{2\sigma^2}\mathbf{x}^T\mathbf{x}\right)}
\end{equation}
where an empirical PDF for a training dataset $\mathbf{x}_1,\mathbf{x}_2,\dots ,\mathbf{x}_N$ is
\begin{equation}
    \hat{p}_e(\mathbf{x})=\frac{1}{N}\sum_{n=1}^{N}\delta(\mathbf{x}-\mathbf{x}_n).
    \label{empirical_pdf}
\end{equation}
In~\eqref{empirical_pdf}, each training sample has a dimension of $p$. Hence, $\delta(\mathbf{x})$ is the $p$-dimensional Dirac delta function.
Then, we obtain the MEPDF as
\begin{equation}
    \begin{split}
         \hat{p}(\mathbf{x})&=\hat{p}_e(\mathbf{x})\ast p_G(\mathbf{x})\\
         &=\frac{1}{N}\sum_{n=1}^{N}\delta(\mathbf{x}-\mathbf{x}_n)\ast p_G(\mathbf{x})\\
         &=\frac{1}{N}\sum_{n=1}^{N}\frac{1}{(2\pi\sigma^2)^{p/2}}\exp{\left(-\frac{1}{2\sigma^2}(\mathbf{x}-\mathbf{x}_n)^T(\mathbf{x}-\mathbf{x}_n)\right)},
    \end{split}
\end{equation}
 where $\ast$, $N$, and $\mathbf{x}_n$ denote convolution, number of the training samples, and $n-th$ training sample respectively.
The classification task is performed using the tilted PDF with a tilting parameter $\boldsymbol{\eta}$, which is given as
 \begin{equation}
     p(\mathbf{x},\boldsymbol{\eta})=\exp{\left(\boldsymbol{\eta}^T\mathbf{x}-K(\boldsymbol{\eta)}+\ln{(\hat{p}(\mathbf{x})})\right)},
 \end{equation}
 where $K(\boldsymbol{\eta})$ is the cumulant generating function of the MEPDF ($\hat{p}(\mathbf{x})$), which is the natural logarithm of the moment generating function~\cite{information_theory}.
The cumulant generating function of the MEPDF is given by~\cite{cgfc}
\begin{equation}
     K(\boldsymbol{\eta})=-\ln{(N)}+\ln{\left(\sum_{n=1}^{N}\exp{(\boldsymbol{\eta}^T\mathbf{x}_n)}\right)} +\frac{1}{2}\sigma^2\boldsymbol{\eta}^T\boldsymbol{\eta}.
\end{equation}
  Classification is performed for the test sample $\mathbf{y}$ by maximizing the tilted PDF $p(\mathbf{y},\boldsymbol{\eta})$. So, the classification rule is given as
 \begin{equation}
     \hat{\boldsymbol{\eta}}=\arg\max_{\boldsymbol{\eta}}\left[\boldsymbol{\eta}^T\mathbf{y}-K(\boldsymbol{\eta})\right]
     \label{estimate_eta}
 \end{equation}
 and 
 \begin{equation}
     \text{class of } \mathbf{y}=\arg\min_{k}\left[\hat{\boldsymbol{\eta}}_k^T\mathbf{y}-K(\hat{\boldsymbol{\eta}}_k)\right]
     \label{classification_rule}
 \end{equation}
 where $k$ denotes the class index. Let $J(\boldsymbol{\eta})=\boldsymbol{\eta}^T\mathbf{y}-K(\boldsymbol{\eta})$, which is a concave function of $\boldsymbol{\eta}$. Its concavity is derived in APPENDIX~\ref{Derivation of concavity of the test statistic}. Then, we can find $\hat{\boldsymbol{\eta}}$ by using gradient ascent rule, given as
 \begin{equation}
     \boldsymbol{\eta}^{t+1}=\boldsymbol{\eta}^{t}+lr\times \frac{dJ(\boldsymbol{\eta})}{d\boldsymbol{\eta}}\bigg|_{\boldsymbol{\eta}=\boldsymbol{\eta}^{t}}
     \label{gradient_ascent}
 \end{equation}
 where $t$ and $lr$ denote the iteration number and the learning rate, respectively.
If we expand $J(\boldsymbol{\eta})$ back, we have
\begin{equation}
     \boldsymbol{\eta}^{t+1}=\boldsymbol{\eta}^{t}+lr\times \left(\mathbf{y}-\frac{dK(\boldsymbol{\eta})}{d\boldsymbol{\eta}}\bigg|_{\boldsymbol{\eta}=\boldsymbol{\eta}^{t}}\right)
     \label{gradient_ascent_expanded}
 \end{equation}
 where
 
 \begin{equation}
    \begin{split}
        \frac{dK(\boldsymbol{\eta})}{d\boldsymbol{\eta}}  =\frac{\sum_{n=1}^{N}\mathbf{x}_n \exp{\left(\boldsymbol{\eta}^T\mathbf{x}_n\right)}}{\sum_{m=1}^{N}\exp{\left(\boldsymbol{\eta}^T\mathbf{x}_m\right)}}+
         \sigma^2\boldsymbol{\eta}.
     \end{split}
 \end{equation}

The test statistic $J(\hat{\boldsymbol{\eta}})$ can be expressed as~\cite{cgfc}:
\begin{equation}
    J(\hat{\boldsymbol{\eta}})= D(\hat{p}(\mathbf{x}_n)||p_u(\mathbf{x}_n)) +  \frac{\|\mathbf{y}-\sum_{n=1}^N \mathbf{x}_{n}\hat{p}(\mathbf{x}_n)\|^2}{2\sigma^2},
\end{equation}
where $D(\cdot||\cdot)$ is the Kullback-Leibler divergence operator, $p_u(\mathbf{x}_n)=1/N$ is uniform PDF, and \begin{equation}
    \hat{p}(\mathbf{x}_n)=\exp{\left(\hat{\boldsymbol{\eta}}^T\mathbf{x}_n\right)}/\sum_{m=1}^{N}\exp{\left(\hat{\boldsymbol{\eta}}^T\mathbf{x}_m\right)}.
\end{equation}.

\section{Cumulant Generating Function Classifier with Any Mollifying Kernel Function}\label{cgfc_any_kernel}
A mollifying kernel function for a single dimension can be denoted as $k(x)$, where the function satisfies the following properties~\cite{kernel_function}:
\begin{itemize}
    \item $\int_{-\infty}^{\infty}k(x)dx=1$,
    \item $k(-x)=k(x)$, and
    \item $k_h(x)=\frac{1}{h}k\left(\frac{x}{h}\right)$ is also a kernel function,
\end{itemize}
where $h>0$ denotes the bandwidth. For the multivariate kernel functions, we obtain
\begin{equation}
    \begin{split}
        k_h(\mathbf{x})&=\prod_{i=1}^{p}k_h(x_i)\\
        &=\prod_{i=1}^{p}\frac{1}{h}k\left(\frac{x_i}{h}\right)
    \end{split}
    \label{multivariate_mollifying_kernel_function}
\end{equation}
if all dimensions of $\mathbf{x}$ are independent and identically distributed and $p$ denotes the dimensionality. Convolving the~\eqref{empirical_pdf} and~\eqref{multivariate_mollifying_kernel_function} yields to MEPDF used in the CGFC as
\begin{equation}
    \begin{split}
         \hat{p}(\mathbf{x})&=\hat{p}_e(\mathbf{x})\ast k_h(\mathbf{x})\\
         &=\frac{1}{N}\sum_{n=1}^{N}\delta(\mathbf{x}-\mathbf{x}_n)\ast k_h(\mathbf{x})\\
         &=\frac{1}{Nh^p}\sum_{n=1}^{N}\prod_{i=1}^{p}k\left(\frac{x_i-x_{n,i}}{h}\right),
    \end{split}\label{mepdf_with_any_kernel}
\end{equation}
where $x_i$ denotes the $i-th$ component of $\mathbf{x}$, and $x_{n,i}$ denotes the $i-th$ component of the training sample $\mathbf{x}_n$.

Moment generating function of $\hat{p}(\mathbf{x})$ defined in~\eqref{mepdf_with_any_kernel} is $E_{\hat{p}}\left[\exp{\left(\boldsymbol{\eta}^T\mathbf{x}\right)}\right]$, where $\boldsymbol{\eta}$ is tilting parameter, and $E_{\hat{p}}\left[\cdot\right]$ is an expectation operator with respect to density function $\hat{p}(\mathbf{x})$.
\begin{equation}
    \begin{split}
        &E_{\hat{p}}\left[\exp{\left(\boldsymbol{\eta}^T\mathbf{x}\right)}\right]=\int_{-\infty}^{\infty}\dots \int_{-\infty}^{\infty}\exp{\left(\boldsymbol{\eta}^T\mathbf{x}\right)}\hat{p}(\mathbf{x})d\mathbf{x}\\
        &=\frac{1}{Nh^p}\sum_{n=1}^{N}\int_{-\infty}^{\infty}\dots \int_{-\infty}^{\infty}\exp{\left(\boldsymbol{\eta}^T\mathbf{x}\right)}\prod_{i=1}^{p}k\left(\frac{x_i-x_{n,i}}{h}\right)d\mathbf{x}\\
        &=\frac{1}{Nh^p}\sum_{n=1}^{N}\int_{-\infty}^{\infty}\dots \int_{-\infty}^{\infty}\prod_{i=1}^{p}\left(\exp{\left({\eta_i}{x_i}\right)}k\left(\frac{x_i-x_{n,i}}{h}\right)d{x_i}\right)\\
        &=\frac{1}{Nh^p}\sum_{n=1}^{N}\prod_{i=1}^{p}\int_{-\infty}^{\infty}\left(\exp{\left({\eta_i}{x_i}\right)}k\left(\frac{x_i-x_{n,i}}{h}\right)d{x_i}\right),
    \end{split}
\end{equation}
where $\eta_i$ is the $i-th$ component of $\boldsymbol{\eta}$.

If we apply change of variables as $u_i=x_i-x_{n,i}$; then, $x_i=u_i+x_{n,i}$ and $dx_i=du_i$. We obtain 
\begin{equation}
    \begin{split}
        &E_{\hat{p}}\left[\exp{\left(\boldsymbol{\eta}^T\mathbf{x}\right)}\right]=\\
        &\frac{1}{Nh^p}\sum_{n=1}^{N}\prod_{i=1}^{p}\int_{-\infty}^{\infty}\left(\exp{\left({\eta_i}{x_i}\right)}k\left(\frac{x_i-x_{n,i}}{h}\right)d{x_i}\right)\\
        &=\frac{1}{Nh^p}\sum_{n=1}^{N}\prod_{i=1}^{p}\int_{-\infty}^{\infty}\left(\exp{\left({\eta_i}{u_i}\right)}\exp{\left({\eta_i}{x_{n,i}}\right)}k\left(\frac{u_i}{h}\right)d{u_i}\right)\\
        &=\frac{1}{Nh^p}\sum_{n=1}^{N}\prod_{i=1}^{p}\left(\exp{\left({\eta_i}{x_{n,i}}\right)}\int_{-\infty}^{\infty}\exp{\left({\eta_i}{u_i}\right)}k\left(\frac{u_i}{h}\right)d{u_i}\right)\\
        &=\frac{1}{Nh^p}\sum_{n=1}^{N}\left[\prod_{i=1}^{p}\exp{\left({\eta_i}{x_{n,i}}\right)}\prod_{i=1}^{p}\int_{-\infty}^{\infty}\exp{\left({\eta_i}{u_i}\right)}k\left(\frac{u_i}{h}\right)d{u_i}\right]\\
        &=\frac{1}{N}\sum_{n=1}^{N}\left[\exp{\left(\boldsymbol{\eta}^T\mathbf{x}_n\right)}\prod_{i=1}^{p}\int_{-\infty}^{\infty}\exp{\left({\eta_i}{u_i}\right)}\frac{1}{h}k\left(\frac{u_i}{h}\right)d{u_i}\right]\\
        &=\frac{1}{N}\sum_{n=1}^{N}\left[\exp{\left(\boldsymbol{\eta}^T\mathbf{x}_n\right)}\prod_{i=1}^{p}\int_{-\infty}^{\infty}\exp{\left({\eta_i}{u_i}\right)}k_h\left({u_i}\right)d{u_i}\right].\\
    \end{split}\label{changeofvariables_mgf_of_mepdf_anykernel}
\end{equation}
If we let $M_{k_h}(\eta_i)$ be a moment generating function of $k_h(u_i)$, then the result obtained in~\eqref{changeofvariables_mgf_of_mepdf_anykernel} becomes
\begin{equation}
    \begin{split}
        &E_{\hat{p}}\left[\exp{\left(\boldsymbol{\eta}^T\mathbf{x}\right)}\right]=\\
        &=\frac{1}{N}\sum_{n=1}^{N}\left[\exp{\left(\boldsymbol{\eta}^T\mathbf{x}_n\right)}\prod_{i=1}^{p}M_{k_h}(\eta_i)\right].
    \end{split}
\end{equation}
Since the dimensions are assumed to be independent and identically distributed from the start of the derivations, we obtain the  following equation:
\begin{equation}
    M_{k_h}(\boldsymbol{\eta})=\prod_{i=1}^{p}M_{k_h}(\eta_i),
\end{equation}
where $M_{k_h}(\boldsymbol{\eta})$ is the moment generating function of mollifying kernel function $k_h(\mathbf{x})$.
Then, the cumulant generating function of the MEPDF used in the CGFC is given as
\begin{equation}
    \begin{split}
        K(\boldsymbol{\eta})&=\ln{\left(E_{\hat{p}}\left[\exp{\left(\boldsymbol{\eta}^T\mathbf{x}\right)}\right]\right)}\\
        &=\ln{\left(\frac{1}{N}\sum_{n=1}^{N}\exp{\left(\boldsymbol{\eta}^T\mathbf{x}_n\right)}M_{k_h}(\boldsymbol{\eta})\right)}\\
        &=-\ln{(N)} + \ln{\left(\sum_{n=1}^{N}\exp{\left(\boldsymbol{\eta}^T\mathbf{x}_n\right)}\right)}+\ln{\left(M_{k_h}(\boldsymbol{\eta})\right)},
    \end{split}
\end{equation}
where $\ln{\left(M_{k_h}(\boldsymbol{\eta})\right)}$ is also the cumulant generating function of the mollifying kernel function $k_h(\mathbf{x})$. The classification process for a test sample $\mathbf{y}$ is the same as defined in Section~\ref{cgfc_original}, where the $\hat{\boldsymbol{\eta}}$ used in classification is found again using the gradient ascent rule as given in \eqref{gradient_ascent_expanded}. The term $\frac{dK(\boldsymbol{\eta})}{d\boldsymbol{\eta}}$ used in~\eqref{gradient_ascent_expanded} is given as
\begin{equation}
    \frac{dK(\boldsymbol{\eta})}{d\boldsymbol{\eta}}=\frac{\sum_{n=1}^{N}\mathbf{x}_n \exp{\left(\boldsymbol{\eta}^T\mathbf{x}_n\right)}}{\sum_{m=1}^{N}\exp{\left(\boldsymbol{\eta}^T\mathbf{x}_m\right)}}+\frac{\frac{dM_{k_h}(\boldsymbol{\eta})}{d\boldsymbol{\eta}}}{M_{k_h}(\boldsymbol{\eta})}.\label{derivative_of_cgf_of_mepdf_with_anykernel}
\end{equation}
As observed in~\eqref{derivative_of_cgf_of_mepdf_with_anykernel}, the CGFC can be applied with any mollifying kernel function whose moment generating function exists and is differentiable where the function is defined. Thus, in the following section, a zero-mean Laplacian PDF is used as the mollifying kernel function.

\section{Cumulant Generating Function Classifier with Laplacian Mollifying Kernel Function}\label{cgf_laplacian}
 A zero-mean Laplacian PDF for a dimensional case is given as
 \begin{equation}
     p_L(x_i)=\frac{1}{2b}\exp{\left(-\frac{|x_i|}{b}\right)}, \quad b>0
 \end{equation}
 where $b$ denotes the scale for the PDF and $x_i$ represents the $i-th$ single dimension. It should be noted that the mollifying kernel variance is still represented as $\sigma^2$ throughout the paper and $\sigma^2=2b^2$ for the Laplacian PDF when the parameter $b$ is used. We use the parameter $b$ to express the PDF for the sake of simplicity.

The multidimensional PDF when independent and identical dimensions are assumed for $\mathbf{x}\in \mathbb{R}^p$ is given as
\begin{equation}
    \begin{split}
        p_L(\mathbf{x})&=\prod_{i=1}^{p}\frac{1}{2b}\exp{\left(-\frac{|x_i|}{b}\right)}\\
        &=\frac{1}{(2b)^p}\exp{\left(-\sum_{i=1}^{p}\frac{|x_i|}{b}\right)}
    \end{split}   
\end{equation}
where $p$ denotes the dimensionality.

$L-1$ norm of $\mathbf{x}$ is $\|\mathbf{x}\|_1:= \sum_{i}^{p}|x_i|$. Then, we can express the Laplacian multidimensional PDF in a different format as
\begin{equation}
    p_L(\mathbf{x})=\frac{1}{(2b)^p}\exp{\left(-\frac{\|\mathbf{x}\|_1}{b}\right)}
\end{equation}

 Then, for the emprical PDF $\hat{p}_e(\mathbf{x})$ given in \eqref{empirical_pdf}, the MEPDF becomes
 \begin{equation}
     \begin{split}
         \hat{p}(\mathbf{x})&=\hat{p}_e(\mathbf{x})\ast p_L(\mathbf{x})\\
         &=\frac{1}{N}\sum_{n=1}^{N}\delta(\mathbf{x}-\mathbf{x}_n)\ast p_L(\mathbf{x})\\
         &=\frac{1}{N}\sum_{n=1}^{N}\frac{1}{(2b)^p}\exp{\left(-\frac{\|\mathbf{x}-\mathbf{x}_n\|_1}{b}\right)}
     \end{split}
 \end{equation}
 where $\ast$, $N$, and $\mathbf{x}_n$ again denote convolution, number of the training samples, and $n-th$ training sample, respectively.

\begin{figure}[htbp]
\centerline{\includegraphics[width=\columnwidth]{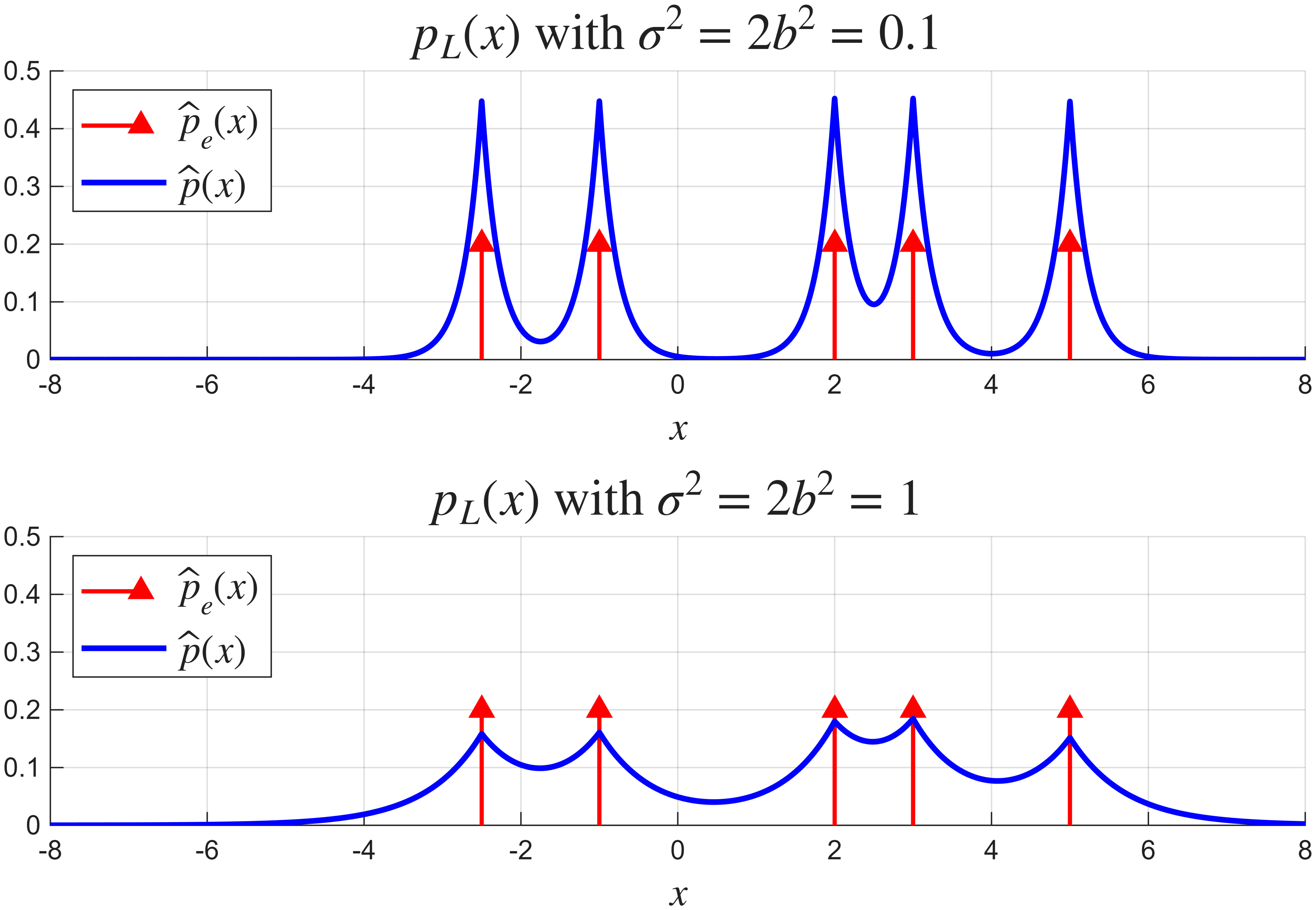}}
\caption{ The MEPDFs ($\hat{p}(x)$) with $\sigma^2=2b^2=0.1$ and $\sigma^2=2b^2=1$}
\label{fig_laplacian}
\end{figure}

Two MEPDFs ($\hat{p}(x)$) with different mollifying kernel variances of the same empirical PDF ($\hat{p}_e(\mathbf{x})$) for a single dimensional case can be seen in Fig.~\ref{fig_laplacian}.

Moment generating function is $E_{\hat{p}}\left[\exp{\left(\boldsymbol{\eta}^T\mathbf{x}\right)}\right]$, where $\boldsymbol{\eta}$ is tilting parameter. 
\begin{equation}
    \begin{split}
        &E_{\hat{p}}\left[\exp{\left(\boldsymbol{\eta}^T\mathbf{x}\right)}\right]=\int_{-\infty}^{\infty}\dots \int_{-\infty}^{\infty}\exp{\left(\boldsymbol{\eta}^T\mathbf{x}\right)}\hat{p}(\mathbf{x})d\mathbf{x}\\
        &=\int_{-\infty}^{\infty}\dots \int_{-\infty}^{\infty}\exp{\left(\boldsymbol{\eta}^T\mathbf{x}\right)} \frac{1}{N}\sum_{n=1}^{N}p_L(\mathbf{x}-\mathbf{x}_n)d\mathbf{x}\\
        &=\frac{1}{N}\sum_{n=1}^{N}\int_{-\infty}^{\infty}\dots \int_{-\infty}^{\infty}\exp{\left(\boldsymbol{\eta}^T\mathbf{x}\right)}p_L(\mathbf{x}-\mathbf{x}_n)d\mathbf{x}
    \end{split}
\end{equation}
 If we apply change of variables as $\mathbf{u}=\mathbf{x}-\mathbf{x}_n$; then, $\mathbf{x}=\mathbf{u}+\mathbf{x}_n$ and $d\mathbf{x}=d\mathbf{u}$. We obtain
\begin{equation}
    \begin{split}
    &E_{\hat{p}}\left[\exp{\left(\boldsymbol{\eta}^T\mathbf{x}\right)}\right]=\\
    &\frac{1}{N}\sum_{n=1}^{N}\exp{\left(\boldsymbol{\eta}^T\mathbf{x}_n\right)}\int_{-\infty}^{\infty}\dots \int_{-\infty}^{\infty}\exp{\left(\boldsymbol{\eta}^T\mathbf{u}\right)}p_L(\mathbf{u})d\mathbf{u}
    \end{split}
\end{equation}
The moment generating function of the Laplacian PDF for a dimensional case is given by $E_{\hat{p}_L}\left[\exp{\left({\eta}^T{x}\right)}\right]=1/(1-b^2\eta^2), \ |\eta|<1/b$~\cite{probability_book}.
Then, for $p$ dimensional case, we obtain
\begin{equation}
    \begin{split}
    \int_{-\infty}^{\infty}\dots \int_{-\infty}^{\infty}\exp{\left(\boldsymbol{\eta}^T\mathbf{u}\right)}p_L(\mathbf{u})d\mathbf{u}=\prod_{i=1}^p\frac{1}{1-b^2\eta_i^2}, \\ i=1,\dots , p, \quad |\eta_i|<\frac{1}{b}
    \end{split}
\end{equation}
where $\eta_i$ is the $i-th$ dimension of the tilting parameter.
 Then, moment generating function for the MEPDF is given as
 \begin{equation}
     \begin{split}
     E_{\hat{p}}\left[\exp{\left(\boldsymbol{\eta}^T\mathbf{x}\right)}\right]=\frac{1}{N}\sum_{n=1}^{N}\exp{\left(\boldsymbol{\eta}^T\mathbf{x}_n\right)}\prod_{i=1}^p\frac{1}{1-b^2\eta_i^2}, \\i=1,\dots , p, \quad |\eta_i|<\frac{1}{b}
     \end{split}
 \end{equation}
 The cumulant generating function of the MEPDF ($K(\boldsymbol{\eta})$) is defined as
 \begin{equation}
     \begin{split}
         &K(\boldsymbol{\eta})=\ln{\left(E_{\hat{p}}\left[\exp{\left(\boldsymbol{\eta}^T\mathbf{x}\right)}\right]\right)}\\&=-\ln{(N)}+\ln{\left(\sum_{n=1}^{N}\exp{(\boldsymbol{\eta}^T\mathbf{x}_n)}\right)} - \ln{\left(\prod_{i=1}^{p}\left(1-b^2\eta_i^2\right)\right)}.\\ &\qquad i=1,\dots , p, \quad |\eta_i|<\frac{1}{b}
     \end{split}
 \end{equation}
 The classification is performed again for the test sample $\mathbf{y}$ by maximizing $J(\boldsymbol{\eta})=\boldsymbol{\eta}^T\mathbf{y}-K(\boldsymbol{\eta})$ as given in~\eqref{estimate_eta}, ~ \eqref{classification_rule},~\eqref{gradient_ascent}, and~\eqref{gradient_ascent_expanded}, 
 where
 \begin{equation}
    \begin{split}
        \frac{dK(\boldsymbol{\eta})}{d\boldsymbol{\eta}}  =\frac{\sum_{n=1}^{N}\mathbf{x}_n \exp{\left(\boldsymbol{\eta}^T\mathbf{x}_n\right)}}{\sum_{m=1}^{N}\exp{\left(\boldsymbol{\eta}^T\mathbf{x}_m\right)}}+
          \begin{bmatrix}
            \frac{\left(2b^2\eta_1\right)}{\left(1-b^2\eta_1^2\right)}\\\vdots\\\frac{\left(2b^2\eta_p\right)}{\left(1-b^2\eta_p^2\right)}
        \end{bmatrix}\\ i=1,\dots , p, \quad |\eta_i|<\frac{1}{b}
     \end{split}
     \label{constrained_optimization}
 \end{equation}
Equation~\eqref{constrained_optimization} demonstrates that the classification task in the CGFC with the Laplacian mollifying kernel function requires constrained optimization unlike the original CGFC. An update leaving the feasible region may lead the diverge of the maximizer.

The behavior of the test statistic varies depending on the distance between the test sample $\mathbf{y}$ and the expected value of the training dataset based on $\hat{p}(\mathbf{x}_n)$ in the CGFC with the Laplacian mollifying kernel, as derived in APPENDIX~\ref{Derivation of properties of the classifier statistic}.
If $\left\|y_i-\sum_{n=1}^N x_{i,n}\hat{p}(\mathbf{x}_n)\right\|\ll b$ where $y_i$ and $x_{i,n}$ denote the $i$-th dimension of $\mathbf{y}$ and $\mathbf{x}_n$, respectively, for all $i$ and $n$, then

\begin{equation}
        J(\hat{\boldsymbol{\eta}})\approx\sum_{i=1}^p \frac{\|y_i-\sum_{n=1}^N x_{i,n}\hat{p}(\mathbf{x}_n)\|^2}{4b^2}+D(\hat{p}(\mathbf{x}_n)||p_u(\mathbf{x}_n)).
\end{equation}
If $\left\|y_i-\sum_{n=1}^N x_{i,n}\hat{p}(\mathbf{x}_n)\right\|\gg b$ for all $i$ and $n$, then
\begin{equation}
        J(\hat{\boldsymbol{\eta}})\approx \sum_{i=1}^p \frac{\|y_i-\sum_{n=1}^N x_{i,n}\hat{p}(\mathbf{x}_n)\|}{b}+D(\hat{p}(\mathbf{x}_n)||p_u(\mathbf{x}_n)).
\end{equation}
 
It should be noted that the distance may not be in the same regime for every dimension. For some dimensions, the distance between the $i$-th component of the test sample $\mathbf{y}$ and the corresponding component of the expected value of the training dataset based on $\hat{p}(\mathbf{x}_n)$ may be much smaller than $b$, whereas for other dimensions it may be much larger than $b$. Consequently, $J(\hat{\boldsymbol{\eta}})$ may contain both scaled squared-distance terms and scaled distance terms corresponding to different dimensions. Since the above approximations were derived for the two asymptotic regimes (($|\cdot|\ll b$) and ($|\cdot|\gg b$)), we expect a smooth transition from a $L_2$-norm-like behavior to a $L_1$-norm-like behavior as the distance increases from very small to very large values relative to $b$.

\section{Minimum Distance Property of the CGFC with Laplacian Mollifying Kernel Function}\label{minimum_distance_propert_of_the_laplacian_cgfc}
We need to have $b>0$ in order to ensure the existence of MLE for $\boldsymbol{\eta}$ when $\mathbf{y}$ is outside the convex hull generated by the training dataset. Otherwise, if $b\to 0^+$, $J(\hat{\boldsymbol{\eta}})\to\infty$ as $\boldsymbol{\eta} \to \infty$. However, the maximization of the normalized log-likelihood function given by
\begin{equation}
    \begin{split}
        J_b(\boldsymbol{\eta})&=bJ(\boldsymbol{\eta})\\
        &=b\boldsymbol{\eta}^T\mathbf{y}-b\ln{\left(\frac{1}{N}\sum_{n=1}^N\exp{\left(\boldsymbol{\eta}^T\mathbf{x}_n\right)}\right)} +\\ &b\ln{\left(\prod_{i=1}^p\left(1-b^2\eta_i^2\right)\right)}.
    \end{split}
\end{equation}
produces a finite limit as $b\to 0^+$ even if the MLE still does not exist, as derived in APPENDIX~\ref{Derivation of minimum distance property}. The maximization results in the expression below:
\begin{equation}
    \max{\lim_{b\to 0^+}J_b(\boldsymbol{\eta})}=d_{min,1},
\end{equation}
where $d_{min,1}$ denotes the minimum L-1 (Manhattan) distance between the test sample $\mathbf{y}$ and the convex hull generated by the training dataset, i.e., $\min{\|\mathbf{y}-\mathbf{x}\|}_{1,\mathbf{x}\in C}$, and $C$ is a convex polytope of the training dataset.
The maximization of the $\sigma^2J(\boldsymbol{\eta})$ for the original CGFC as $\sigma^2\to 0^+$ is defined in~\cite{cgfc} as:
\begin{equation}
    \max{\lim_{\sigma^2\to 0^+}}2\sigma^2J(\boldsymbol{\eta})=d_{min}^2,
\end{equation}
where $J(\boldsymbol{\eta})$ in this equation is the test statistic of the original CGFC and $d_{min}$ is the minimum L-2 (Euclidean) distance.
Those results show that CGFC with the Laplacian mollifying kernel function preserves the minimum distance to convex hull property differently as well.

\section{Results}\label{results}
To compare the performance of the original CGFC and the CGFC with the Laplacian mollifying kernel function, we perform several experiments on MNIST hand-written digits~\cite{mnist}, five datasets from the UCI Machine Learning Repository~\cite{uci}, and a cycle-level version of the NASA lithium-ion battery degradation dataset. Original measurements for the battery degradation dataset were collected by the NASA Ames Prognostics Center of Excellence ~\cite{original_battery_dataset}. The cycle-level version is the preprocessed version, which is obtained from a publicly available Kaggle repository~\cite{kaggle_nasa_battery}. The experimental setups and results are given for the MNIST data in Section~\ref{mnist_subsection}, for datasets from the UCI Machine Learning Repository in Section~\ref{UCI_subsection}, and for the battery dataset in Section~\ref{battery_subsection}. The mollifying kernel variance value is set to $\sigma^2=2b^2=0.1$ for the original CGFC and the CGFC with the Laplacian mollifying kernel function in all experiments. MATLAB is used for all experiments and datasets.
\subsection{MNIST}\label{mnist_subsection}
The MNIST dataset contains 10 classes of hand-written digits with 60,000 training samples and 10,000 test samples. Each image has a dimensionality of $28\times 28$ corresponding to grayscale pixels, and each pixel has a value range of $0$ to $255$. Normalization is applied by dividing the pixel values by $255$. The $784\times 1$ vectors are used for classification, which are the concatenated version of the $28\times 28$ matrices. The resulting accuracies are $98.45\%$ for the original CGFC and $98.47\%$ for the CGFC with the Laplacian mollifying kernel function on the MNIST dataset.
\subsection{UCI Machine Learning Repository}\label{UCI_subsection}
In this study, five datasets from the UCI Machine Learning repository are utilized: Bank Note Authentication, Breast Cancer Wisconsin (Original), Letter Recognition, Libras Movement, and Vertebral. The training and test samples for each class in all five datasets were split using a $90\%-10\%$ ratio. Characteristics and experimental setup of these datasets are provided in Table~\ref{table_uci_datasets} and Table~\ref{table_uci_datasets_experimental_setup}, respectively. The experimental results (accuracies) using the CGFCs corresponding to these datasets are given in Table~\ref{table_uci_datasets_results}. 

\begin{table}[htbp]
\centering
\caption{Summary of Five Datasets from UCI Machine Learning Repository}
\begin{tabular}{c c c}
\hline
Dataset& 
\# of Classes& 
\# of Features  \\
\hline
Bank Note& 
2& 
4 \\
Breast Cancer& 
2& 
9 \\
Letter& 
26& 
16 \\
Libras Mov.& 
15& 
90 \\
Vertebral& 
2& 
6 \\
\hline
\end{tabular}
\label{table_uci_datasets}
\end{table}

\begin{table}[htbp]
\centering
\caption{Experimental Setup of Five Datasets from UCI Machine Learning Repository}
\begin{tabular}{c c c}
\hline
Dataset& 
 \# of Training Data & \# of Test Data \\
\hline
Bank Note& 
 1234 & 138 \\
Breast Cancer& 
 628 & 71 \\
Letter& 
  17987 & 2013 \\
Libras Mov.& 
 315 & 45 \\
Vertebral& 
 279 & 31 \\
\hline
\end{tabular}
\label{table_uci_datasets_experimental_setup}
\end{table}

\begin{table}[htbp]
\centering
\caption{Accuracies($\%$) using the original CGFC and the CGFC with the Laplacian mollifying kernel function for Five Datasets from UCI Machine Learning Repository}
\begin{tabular}{c c c}
\hline
Dataset& 
Original CGFC & 
CGFC with the Laplacian Kernel \\
\hline
Bank Note& 
100.00\%& 
100.00\% \\
Breast Cancer& 
97.18\%& 
 97.18\%\\
Letter& 
94.54\%& 
94.59\%\\
Libras Mov.& 
88.89\%& 
88.89\%\\
Vertebral& 
87.10\%& 
87.10\% \\
\hline
\end{tabular}
\label{table_uci_datasets_results}
\end{table}

\subsection{Battery Dataset}\label{battery_subsection}
State of health (SOH) is an important indicator of a battery's health condition and aging relative to its brand-new state~\cite{berecibar2016}. The cycle-level battery degradation dataset consists of multiple batteries and includes the charging/discharging temperature, voltage, and the corresponding SOH values for each cycle.

In this study, a sliding window of ten consecutive cycles is employed to generate the data samples. A sample is labeled as \emph{healthy} if the SOH values of all ten cycles are higher than $85\%$, whereas it is labeled as \emph{unhealthy} if the SOH values of all ten cycles are lower than $85\%$. Windows containing both healthy and unhealthy SOH values are discarded. Each sample consists of the temperature and voltage measurements from ten consecutive cycles together with their first-order differences between successive cycles. Consequently, each sample is represented by a 38-dimensional feature vector.

The experiments are conducted using four batteries with identification numbers B0005, B0006, B0007, and B0018. Since consecutive sliding windows share a large number of common cycles, using the same battery for both training and testing would introduce a significant correlation between the datasets and lead to overly optimistic classification performance. To avoid this issue, Battery B0007 is used exclusively for testing, while Batteries B0005, B0006, and B0018 are used for training. This battery-wise split eliminates overlapping samples between the training and test sets and provides a more realistic evaluation of the proposed classifier.

A total of 384 training and 141 test samples were generated. For each trial, 300 training samples (150 from each class) were randomly selected from the training set, while 130 test samples (65 from each class) were randomly selected from the test set. 100 independent trials were conducted using the {\em rng(k)} command where ``{\em k}'' represents the trial number. The average accuracy achieved by the original CGFC is $90.35\%$, while the proposed CGFC with the Laplacian mollifying kernel function achieves an average accuracy of $90.38\%$.

\subsection{Sinusoidal Data}\label{sinusoidal_dataset}
In this subsection, sinusoidal signals with uniformly distributed frequencies are used for classification experiments. There are $4$ classes of sinusoidal functions that correspond to different uniformly distributed frequency ranges. Each class is defined as 
\begin{equation*}
    C_m:\cos{(2\pi f_m k)}+n[k],\quad k=0,1,\dots,99,
\end{equation*}
where $n[k]$ denotes the noise and
\begin{equation*}
    f_{m}\sim \mathcal{U}(F_m-0.03,F_m+0.03)
\end{equation*}
where $F_m$ is the mean fundamental frequency for the class $m$. The mean fundamental frequencies are $F_1=0.10$, $F_2=0.20$, $F_3=0.30$, and $F_4=0.40$.
Three different independent and identically distributed distribution types for noise are considered: Gaussian, Laplacian, and Gamma distributions.
The Gaussian and Laplacian noise elements have zero-mean, and all noise types are arranged to have a variance of $1$. The Gamma noise PDF is given as
\begin{equation}
    p_{\Gamma}(x)=\frac{x^{\alpha -1}\exp{(-x/\theta)}}{\Gamma (\alpha)\theta^{\alpha}}, \quad x\geq 0,
\end{equation}
where $\Gamma(\cdot)$ denotes the Gamma function, $\alpha=2$, and $\theta=1/\sqrt{2}$.
$1000$ test samples are used for each class to conduct the experiments. The results are presented in Table~\ref{table_sinusoidal_results1} and~\ref{table_sinusoidal_results2},  corresponding to the cases where the number of training samples per class is $N=100$ and $N=1000$, respectively. All test and training samples were generated using MATLAB.

\begin{table}[htbp]
\centering
\caption{Accuracies($\%$) using the original CGFC and the CGFC with the Laplacian mollifying kernel function for the sinusoidal signals under different noise types, with $100$ training samples per class.}
\begin{tabular}{c c c}
\hline
Dataset& 
Original CGFC & 
CGFC with the Laplacian Kernel \\
\hline
Gaussian noise& 
98.38\%& 
97.55\% \\
Laplacian noise& 
98.67\%& 
 99.67\%\\
Gamma noise& 
98.00\%& 
98.92\%\\
\hline
\end{tabular}
\label{table_sinusoidal_results1}
\end{table}

\begin{table}[htbp]
\centering
\caption{Accuracies($\%$) using the original CGFC and the CGFC with the Laplacian mollifying kernel function for the sinusoidal signals under different noise types, with $1000$ training samples per class.}
\begin{tabular}{c c c}
\hline
Dataset& 
Original CGFC & 
CGFC with the Laplacian Kernel \\
\hline
Gaussian noise& 
99.90\%& 
99.85\% \\
Laplacian noise& 
99.80\%& 
 99.98\%\\
Gamma noise& 
99.60\%& 
99.88\%\\
\hline
\end{tabular}
\label{table_sinusoidal_results2}
\end{table}

\section{Conclusion}\label{conclusions}

In this work, the original CGFC and the proposed CGFC with a new mollifying kernel function are tested on many real-life datasets and artificially generated datasets with varying dimensionalities. Also, the test statistics of the CGFCs are compared mathematically.
Key findings are:
\begin{enumerate}
    \item The CGFC can be used with a mollifying kernel function whose moment generating function exists and is differentiable where the function is defined.
    \item The CGFC with the Laplacian mollifying kernel function works as well as the CGFC with the Gaussian mollifying kernel function, as shown by datasets such as MNIST and battery degradation.
    \item The concave optimization process during the classification requires a constrained optimization unlike the CGFC with the Gaussian kernel, because the tilting parameter has a finite interval in order for the cumulant generating function to exist.
    \item The constrained optimization range is directly determined by the mollifying kernel variance value.
    \item The CGFC with the Laplacian mollifying kernel function preserves the minimum distance to convex hull property, as in the original CGFC in a different way when the hyperparameter goes to $0^+$. The test statistic of the Laplacian CGFC, when scaled by $b$, converges as $b\to0^+$ to the minimum L-1 distance between the test sample outside the convex polytope and the convex polytope of the training samples. However, the test statistic of the original CGFC, when scaled by $2\sigma^2$, converges as $\sigma^2\to 0^+$ to the square of the minimum L-2 distance between the test sample outside the convex polytope and the convex polytope of the training samples.
    \item The test statistic of the CGFC with the Laplacian mollifying kernel function consist of a distance term and a Kullback-Leibler divergence term, as in the original CGFC. However, unlike the original CGFC, distance term might exhibit a smooth transition between $L_2$ and $L_1$ norm behavior, based on the relative magnitude of the distance with respect to the value of the mollifying kernel variance $b$, whereas the distance term of the test statistic in the original CGFC is purely as $L_2$ norm.
\end{enumerate}
\appendices

\section{\break Derivation of concavity of the test statistic}\label{Derivation of concavity of the test statistic}
The function $f(\mathbf{x})$ is called convex in $\mathbf{x}$ if and only if the following condition holds:
\begin{equation}
    \begin{split}
        f(\beta\mathbf{x}_1+(1-\beta)\mathbf{x}_2)\leq \beta f(\mathbf{x}_1)+(1-\beta)f(\mathbf{x}_2),&\\
        0<\beta<1&.
    \end{split}\label{convexity_condition}
\end{equation}
The Hölder's inequality states that
\begin{equation}
    \|fg\|_1\leq \|f\|_p \|g\|_q,
\end{equation}
where $\frac{1}{p}+\frac{1}{q}=1$. This inequality can be used for the integrals as
\begin{equation}
\begin{split}
   \int_{-\infty}^{\infty}\cdots \int_{-\infty}^{\infty}|fg|d\mathbf{x}\leq &\left(\int_{-\infty}^{\infty}\cdots \int_{-\infty}^{\infty}|f|^pd\mathbf{x}\right)^\frac{1}{p}\times \\&\left(\int_{-\infty}^{\infty}\cdots \int_{-\infty}^{\infty}|g|^qd\mathbf{x}\right)^\frac{1}{q}.
   \end{split}\label{holders_ineq_integral}
\end{equation}
The cumulant generating function $K(\boldsymbol{\eta})=\ln{\left(E_{\hat{p}}\left[\exp{\left(\boldsymbol{\eta}^T\mathbf{x}\right)}\right]\right)}$ is calculated using the following integral:
 \begin{equation}
     K(\boldsymbol{\eta})=\ln{\left(\int_{-\infty}^{\infty}\cdots \int_{-\infty}^{\infty}\exp{\left(\boldsymbol{\eta}^T\mathbf{x}\right)}\hat{p}(\mathbf{x})d\mathbf{x}\right)}.
 \end{equation}
 If we let $f=\exp{\left(\beta \boldsymbol{\eta}_1^T\mathbf{x}\right)}\hat{p}(\mathbf{x})^{\beta}$, $g=\exp{\left((1-\beta) \boldsymbol{\eta}_2^T\mathbf{x}\right)}\hat{p}(\mathbf{x})^{1-\beta}$, $p=1/\beta$, and $q=1/(1-\beta)$, we obtain the following equations:
\begin{equation}
    \begin{split}
        &\int_{-\infty}^{\infty}\cdots \int_{-\infty}^{\infty}|fg|d\mathbf{x}=\\
        &\int_{-\infty}^{\infty}\cdots \int_{-\infty}^{\infty}\exp{\left(\left(\beta \boldsymbol{\eta}_1^T+(1-\beta)\boldsymbol{\eta}_2^T\right)\mathbf{x}\right)}\hat{p}(\mathbf{x})d\mathbf{x}=\\
        &\exp{\left(K(\beta \boldsymbol{\eta}_1+(1-\beta)\boldsymbol{\eta}_2)\right)}.
    \end{split}\label{holder_1}
\end{equation}
\begin{equation}
    \begin{split}
        &\left(\int_{-\infty}^{\infty}\cdots \int_{-\infty}^{\infty}|f|^pd\mathbf{x}\right)^\frac{1}{p}=\\
        &\left(\int_{-\infty}^{\infty}\cdots \int_{-\infty}^{\infty}\left|\exp{\left(\beta \boldsymbol{\eta}_1^T\mathbf{x}\right)}\hat{p}(\mathbf{x})^{\beta}\right|^{1/\beta}d\mathbf{x}\right)^\beta=\\
        &\exp{\left(\beta K(\boldsymbol{\eta}_1)\right)}.
    \end{split}\label{holder_2}
\end{equation}
\begin{equation}
    \begin{split}
        &\left(\int_{-\infty}^{\infty}\cdots \int_{-\infty}^{\infty}|g|^qd\mathbf{x}\right)^\frac{1}{q}=\\
        &\left(\int_{-\infty}^{\infty}\cdots \int_{-\infty}^{\infty}\left|\exp{\left((1-\beta) \boldsymbol{\eta}_2^T\mathbf{x}\right)}\hat{p}(\mathbf{x})^{1-\beta}\right|^{1/(1-\beta)}d\mathbf{x}\right)^{1-\beta}=\\
        &\exp{\left((1-\beta) K(\boldsymbol{\eta}_2)\right)}.
    \end{split}\label{holder_3}
\end{equation}
If we first apply~\eqref{holders_ineq_integral} for~\eqref{holder_1},~\eqref{holder_2}, and~\eqref{holder_3} and then take the natural logarithm, we obtain
\begin{equation}
    \begin{split}
        \exp{\left(K(\beta \boldsymbol{\eta}_1+(1-\beta)\boldsymbol{\eta}_2)\right)}&\leq \exp{\left(\beta K( \boldsymbol{\eta}_1)\right)}\exp{\left((1-\beta)K(\boldsymbol{\eta}_2)\right)}\\
        K(\beta \boldsymbol{\eta}_1+(1-\beta)\boldsymbol{\eta}_2)&\leq  \beta K( \boldsymbol{\eta}_1)+(1-\beta)K(\boldsymbol{\eta}_2),
    \end{split}
\end{equation}
which satisfies the convexity condition given in~\eqref{convexity_condition}.
The test statistic is $J(\boldsymbol{\eta})=\boldsymbol{\eta}^T\mathbf{y}- K(\boldsymbol{\eta})$. The first term $\boldsymbol{\eta}^T\mathbf{y}$ is a linear function of $\boldsymbol{\eta}$, which is both concave and convex. The second term $- K(\boldsymbol{\eta})$ is the negative of the convex function $K(\boldsymbol{\eta})$, which makes it concave. Then, the test statistic is also concave function of $\boldsymbol{\eta}$ because it consists of the addition of two concave terms.

\section{\break Derivation of properties of the classifier statistic}\label{Derivation of properties of the classifier statistic}
The value of the test statistic used in the classification for the CGFC with the Laplacian mollifying kernel function is $J(\hat{\boldsymbol{\eta}})$ where $\hat{\boldsymbol{\eta}}$ satisfies the equation below.
\begin{equation}
\mathbf{y}=\frac{\sum_{n=1}^{N}\mathbf{x}_n\exp{\left(\hat{\boldsymbol{\eta}}^T\mathbf{x}_n\right)}}{\sum_{m=1}^{N}\exp{\left(\hat{\boldsymbol{\eta}}^T\mathbf{x}_m\right)}} +
          \begin{bmatrix}
            \frac{\left(2b^2\hat{\eta}_1\right)}{\left(1-b^2\hat{\eta}_1^2\right)}\\\vdots\\\frac{\left(2b^2\hat{\eta}_p\right)}{\left(1-b^2\hat{\eta}_p^2\right)}
        \end{bmatrix} \label{equation_for_y_and_eta}  
\end{equation}
For the rest of the derivations, the term simplifications are given below.
\begin{equation*}
    \begin{split}
        Q&=\sum_{m=1}^{N}\exp{\left(\hat{\boldsymbol{\eta}}^T\mathbf{x}_m\right)}, 
        \\\hat{p}(\mathbf{x}_n)&=\exp{\left(\hat{\boldsymbol{\eta}}^T\mathbf{x}_n\right)}/\sum_{m=1}^{N}\exp{\left(\hat{\boldsymbol{\eta}}^T\mathbf{x}_m\right)},
        \\\boldsymbol{\Gamma}(\hat{\boldsymbol{\eta}})&=\begin{bmatrix}
            \frac{\left(2b^2\hat{\eta}_1\right)}{\left(1-b^2\hat{\eta}_1^2\right)}\dots\frac{\left(2b^2\hat{\eta}_p\right)}{\left(1-b^2\hat{\eta}_p^2\right)}
        \end{bmatrix} ^T .
    \end{split}
\end{equation*}

Then, we can rewrite the equation \eqref{equation_for_y_and_eta} as
\begin{equation}
    \mathbf{y}=\sum_{n=1}^{N}\mathbf{x}_n\hat{p}(\mathbf{x}_n)+\boldsymbol{\Gamma}(\hat{\boldsymbol{\eta}})
\end{equation}
Then, we obtain
\begin{equation}
    \begin{split}
        J(\hat{\boldsymbol{\eta}})&=\hat{\boldsymbol{\eta}}^T\mathbf{y}-K(\hat{\boldsymbol{\eta}})\\
        &=\hat{\boldsymbol{\eta}}^T\boldsymbol{\Gamma}(\hat{\boldsymbol{\eta}})+\hat{\boldsymbol{\eta}}^T\sum_{n=1}^{N}\mathbf{x}_n\hat{p}(\mathbf{x}_n)-\ln{\left(\frac{1}{N}Q\right)}+\\ &\ln{\left( \prod_{i=1}^p\left(1-b^2\hat{\eta}_i^2\right) \right)}\\
        &=\sum_{i=1}^p\left[\frac{\left(2b^2\hat{\eta}_i^2\right)}{\left(1-b^2\hat{\eta}_i^2\right)}+\ln{\left(1-b^2\hat{\eta}_i^2\right)}\right]+\\
        &\hat{\boldsymbol{\eta}}^T\sum_{n=1}^{N}\mathbf{x}_n\hat{p}(\mathbf{x}_n)-\ln{\left(\frac{1}{N}Q\right)}.
    \end{split}\label{the_way_to_kld}
\end{equation}
The term $W=\hat{\boldsymbol{\eta}}^T\sum_{n=1}^{N}\mathbf{x}_n\hat{p}(\mathbf{x}_n)-\ln{\left(\frac{1}{N}Q\right)}$ in \eqref{the_way_to_kld} can be rewritten as
\begin{equation}
    \begin{split}
        W&=\sum_{n=1}^{N}\hat{\boldsymbol{\eta}}^T\mathbf{x}_n\hat{p}(\mathbf{x}_n)-\ln{\left(\frac{1}{N}Q\right)}\\
        &=\sum_{n=1}^{N}\ln{(\exp{(\hat{\boldsymbol{\eta}}^T\mathbf{x}_n))}}\hat{p}(\mathbf{x}_n)+\ln{(N)}-\ln{(Q)}\\
        &=\sum_{n=1}^{N}\ln{(\hat{p}(\mathbf{x}_n)Q)}\hat{p}(\mathbf{x}_n)+\ln{(N)}-\ln{(Q)}\\
        &=\sum_{n=1}^{N}\ln{(\hat{p}(\mathbf{x}_n))}\hat{p}(\mathbf{x}_n)+\ln{(Q)}\sum_{n=1}^N\hat{p}(\mathbf{x}_n)+\ln{(N)}-\ln{(Q)}\\
        &=\sum_{n=1}^{N}\ln{(\hat{p}(\mathbf{x}_n))}\hat{p}(\mathbf{x}_n)+\ln{(N)}\sum_{n=1}^N\hat{p}(\mathbf{x}_n)\\
        &=\sum_{n=1}^{N}\ln{\left(\frac{\hat{p}(\mathbf{x}_n)}{(1/N)}\right)}\hat{p}(\mathbf{x}_n)\\
        &=D(\hat{p}(\mathbf{x}_n)||p_u(\mathbf{x}_n)),
    \end{split}
\end{equation}
where $p_u(\mathbf{x}_n)=1/N$ represents the uniform empirical density of the independent and identically distributed training samples.
In general, we can express the test statistic used in the classification task as
\begin{equation}
     J(\hat{\boldsymbol{\eta}})=\sum_{i=1}^p\left[\frac{\left(2b^2\hat{\eta}_i^2\right)}{\left(1-b^2\hat{\eta}_i^2\right)}+\ln{\left(1-b^2\hat{\eta}_i^2\right)}\right]+D(\hat{p}(\mathbf{x}_n)||p_u(\mathbf{x}_n)).\label{j_eta_general_form}
\end{equation}
Using \eqref{equation_for_y_and_eta} leads to 
\begin{equation}
    S_i=y_i-\sum_{n=1}^N x_{i,n}\hat{p}(\mathbf{x}_n)=\frac{2b^2\hat{\eta}_i}{1-b^2\hat{\eta}_i^2}\label{equation_for_s_i},
\end{equation}
where $y_i$ and $x_{i,n}$ denote the $i$-th dimension of $\mathbf{y}$ and $\mathbf{x}_n$, respectively. 
By solving \eqref{equation_for_s_i} and considering $|\eta_i|<1/b$, we obtain
\begin{equation}
    \hat{\eta}_i=\frac{-1+\sqrt{1+S_i^2/b^2}}{S_i}.
\end{equation}
Then, $J(\hat{\boldsymbol{\eta}})$ can be expressed in terms of $S_i$:
\begin{equation}
    \begin{split}
        &J(\hat{\boldsymbol{\eta}})=\\&\sum_{i=1}^p \left(-1+\sqrt{1+S_i^2/b^2}+\ln{\left[\frac{2b^2}{S_i^2}\left(-1+\sqrt{1+S_i^2/b^2}\right)\right]}\right)\\
        &+D(\hat{p}(\mathbf{x}_n)||p_u(\mathbf{x}_n)).
    \end{split}\label{j_eta_with_s_i}
\end{equation}
First, we assume that $|S_i|\ll b$ for $i=1,\dots,p$. This assumption leads to $S_i^2\ll b^2$, which allows us to use the Taylor expansion for $\sqrt{1+S_i^2/b^2}$. The resulting $J(\hat{\boldsymbol{\eta}})$ using the Taylor expansion for the square-root operator is:
\begin{equation}
         J(\hat{\boldsymbol{\eta}})\approx\sum_{i=1}^p \left(\frac{1}{2}\frac{S_i^2}{b^2}+\ln{\left[1-\frac{1}{4}\frac{S_i^2}{b^2}\right]}\right)+D(\hat{p}(\mathbf{x}_n)||p_u(\mathbf{x}_n)).
\end{equation}
The fact that $S_i^2\ll b^2$ allows us to use the Taylor expansion for $\ln{\left(1-\frac{1}{4}\frac{S_i^2}{b^2}\right)}$ as well. The final expression for the test statistic with the condition of $|S_i|\ll b$ becomes:
\begin{equation}
    \begin{split}
        J(\hat{\boldsymbol{\eta}})&\approx\sum_{i=1}^p \left(\frac{1}{2}\frac{S_i^2}{b^2}-\frac{1}{4}\frac{S_i^2}{b^2}\right)+D(\hat{p}(\mathbf{x}_n)||p_u(\mathbf{x}_n))\\
        &\approx\sum_{i=1}^p \frac{S_i^2}{4b^2}+D(\hat{p}(\mathbf{x}_n)||p_u(\mathbf{x}_n))\\
        &\approx\sum_{i=1}^p \frac{\|y_i-\sum_{n=1}^N x_{i,n}\hat{p}(\mathbf{x}_n)\|^2}{4b^2}+D(\hat{p}(\mathbf{x}_n)||p_u(\mathbf{x}_n)).
    \end{split}
\end{equation}

Secondly, we assume that $|S_i|\gg b$ for $i=1,\dots,p$. This assumption enables us to use the Taylor expansion with $b^2/S_i^2\ll 1$, which requires the rearrangement of $J(\hat{\boldsymbol{\eta}})$ as:
\begin{equation}
    \begin{split}
        & J(\hat{\boldsymbol{\eta}})=\sum_{i=1}^p \Bigg(-1+\frac{|S_i|}{b}\sqrt{1+b^2/S_i^2}+\cdots \\
        &\ln{\left[\frac{2b^2}{S_i^2}\left(-1+\frac{|S_i|}{b}\sqrt{1+b^2/S_i^2}\right)\right]}\Bigg)+D(\hat{p}(\mathbf{x}_n)||p_u(\mathbf{x}_n)).
    \end{split}
\end{equation}
Then, using the Taylor expansion for the square-root operator leads to the equation below:
\begin{equation}
    \begin{split}
        J(\hat{\boldsymbol{\eta}})&\approx\sum_{i=1}^p \left(-1+\frac{|S_i|}{b}+\ln{\left[\frac{2b}{|S_i|}\right]}\right)+D(\hat{p}(\mathbf{x}_n)||p_u(\mathbf{x}_n))\\
        &\approx \sum_{i=1}^p \left(-1+\frac{|S_i|}{b}+\ln{(2)} - \ln{\left[\frac{|S_i|}{b}\right]}\right)+D(\hat{p}(\mathbf{x}_n)||p_u(\mathbf{x}_n))\\
        &\approx \sum_{i=1}^p \frac{|S_i|}{b}+D(\hat{p}(\mathbf{x}_n)||p_u(\mathbf{x}_n))\\
        &\approx \sum_{i=1}^p \frac{\|y_i-\sum_{n=1}^N x_{i,n}\hat{p}(\mathbf{x}_n)\|}{b}+D(\hat{p}(\mathbf{x}_n)||p_u(\mathbf{x}_n)).
    \end{split}
\end{equation}

\section{\break Derivation of minimum distance property}\label{Derivation of minimum distance property}
We consider the maximization of $\lim_{b\to0^+}J_b(\boldsymbol{\eta})=\lim_{b\to0^+}bJ(\boldsymbol{\eta})$ where the test sample $\mathbf{y}$ is outside of the convex hull generated by the training dataset $\{\mathbf{x}_1,\dots,\mathbf{x}_N\}$. 
\begin{equation}
    \begin{split}
        J_b(\boldsymbol{\eta})&=b\boldsymbol{\eta}^T\mathbf{y}-b\ln{\left(\frac{1}{N}\sum_{n=1}^N\exp{\left(\boldsymbol{\eta}^T\mathbf{x}_n\right)}\right)} +\\ &b\ln{\left(\prod_{i=1}^p\left(1-b^2\eta_i^2\right)\right)}.
    \end{split}
\end{equation}

When we let $b\to 0^+$, we require the domain of the cumulant generating function is:
\begin{equation}
    \begin{split}
        \mathcal{D}_b&=\{\boldsymbol{\eta}:b^2\eta_i^2\leq \alpha^2<1, i=1,2,\dots, p\}\\
        \mathcal{D}_b&=\{\boldsymbol{\eta}:\max_{i}|\eta_i|\leq \frac{\alpha}{b}, i=1,2,\dots, p\}\\
        \mathcal{D}_b&=\{\boldsymbol{\eta}:\|\boldsymbol{\eta}\|_{\infty}\leq \frac{\alpha}{b}, i=1,2,\dots, p\},
    \end{split}    
\end{equation}
where we assume that $\alpha>0$. The infinity norm is defined as $\|\boldsymbol{\eta}\|_{\infty}=\max_{i=1,2,\dots,p}|\eta_i|$.
To maximize $\lim_{b\to 0^+} J_b(\boldsymbol{\eta})$, we need to set $\mathbf{u}=\boldsymbol{\eta}/\|\boldsymbol{\eta}\|_{\infty}$, where the unit vector $\mathbf{u}$ has $|u_i|\leq 1$ for all $i$. We can let $J(\boldsymbol{\eta})=J'(\mathbf{u},\|\boldsymbol{\eta}\|_{\infty})$ by  using this parameterization. The domain of $J'(\mathbf{u},\|\boldsymbol{\eta}\|_{\infty})$ becomes
\begin{equation}
    \mathcal{D}_b=\{(\mathbf{u},\|\boldsymbol{\eta}\|_{\infty}):|u_i|\leq1, i=1,2,\dots,p;\|\boldsymbol{\eta}\|_{\infty}\leq\frac{\alpha}{b}\}
\end{equation}
To attain a unique limit, we let $b\to 0^+$ and $\|\boldsymbol{\eta}\|_{\infty}\to \infty$ with $\alpha=\|\boldsymbol{\eta}\|_{\infty}b$ hold constant. As a result, we have the following equation:
\begin{equation}
    \begin{split}
        J_b(\boldsymbol{\eta})&=bJ'(\mathbf{u},\|\boldsymbol{\eta}\|_{\infty})\\
        &=b\|\boldsymbol{\eta}\|_{\infty}\mathbf{u}^T\mathbf{y}-b\ln{\left(\frac{1}{N}\sum_{n=1}^N\exp{\left(\|\boldsymbol{\eta}\|_{\infty}\mathbf{u}^T\mathbf{x}_n\right)}\right)} +\\ &b\ln{\left(\prod_{i=1}^p\left(1-b^2 \|\boldsymbol{\eta}\|_{\infty}^2u_i^2\right)\right)}\\
        &=-b\ln{\left(\frac{1}{N}\sum_{n=1}^N\exp{\left(\frac{\alpha\mathbf{u}^T(\mathbf{x}_n-\mathbf{y})}{b}\right)}\right)} +\\ &\underbrace{b\ln{\left(\prod_{i=1}^p\left(1-\alpha^2u_i^2\right)\right)}}_{\zeta(b)}.
    \end{split}
\end{equation}
We observe that $\lim_{b\to 0^+}\zeta(b)=0$ since for each $i$, $|u_i|\leq 1$, and therefore $\ln{(1-\alpha^2u_i^2)}\geq\ln{(1-\alpha^2)}$ and $1-\alpha^2 >0$. So, $\ln{(1-\alpha^2u_i^2)}$ is finite and $\lim_{b\to 0^+}\zeta(b)=0$.

Then, we wish to evaluate the limit of $f(b)=b\ln{\left(\sum_{n=1}^N\exp{(\alpha a_n/b)}\right)}$ as $b\to 0^+$, where $\alpha>0$ and $a_1\leq a_2\leq \cdots \leq a_k<a_{k+1}=a_{k+2}=\cdots = a_N$. We assume that $N-k$ values are maxima and denote the maximum by $a^*$. Then we have
\begin{equation}
    \begin{split}
        &f(b)=b\ln{\left(\sum_{n=1}^N\exp{(\alpha (a_n-a^*)/b)}\right)}+\alpha a^*\\
        &=b\ln{\left(\sum_{n=1}^k\exp{(\alpha (a_n-a^*)/b)}+\sum_{n=k+1}^N\exp{(\alpha (a_n-a^*)/b)}\right)}\\
        &+\alpha a^*.
    \end{split}
\end{equation}
As $b\to 0^+$, the first sum goes to zero since $a_n-a^*<0$. For the second sum, $a_n-a^*=0$, we have $\lim_{b\to 0^+}f(b)=\lim_{b\to 0^+}b\ln{(N-k)}+\alpha a^*=\alpha a^*$.

The final expression for the limit is
\begin{equation}
    \begin{split}
        \lim_{b\to 0^+}J_b(\boldsymbol{\eta})&= \lim_{b\to 0^+}bJ'(\mathbf{u},\|\boldsymbol{\eta}\|_{\infty})\\
        &=-\alpha \max_{n}\mathbf{u}^T(\mathbf{x}_n-\mathbf{y})\\
        &=\alpha (\mathbf{u}^T\mathbf{y}- \max_{n}(\mathbf{u}^T\mathbf{x}_n)).
    \end{split}
\end{equation}
We recall that the convex hull of the training points $\{\mathbf{x}_1,\dots,\mathbf{x}_N\}$, denoted by $\mathcal{C}$, is
\begin{equation}
    \mathcal{C}:\{\mathbf{x}:\mathbf{x}=\sum_{n=1}^N\lambda_n\mathbf{x}_n,\lambda_n\geq0,\sum_{n=1}^N\lambda_n=1\}.
\end{equation}
Then, for all $\mathbf{x}\in \mathcal{C}$
\begin{equation}
    \begin{split}
        \mathbf{u}^T\mathbf{x}&=\mathbf{u}^T\left(\sum_{n=1}^N\lambda_n\mathbf{x}_n\right)\\
        &=\sum_{n=1}^N\lambda_n\mathbf{u}^T\mathbf{x}_n\\
        &\leq\sum_{n=1}^N\lambda_n\max_{n}(\mathbf{u}^T\mathbf{x}_n)=\max_{n}(\mathbf{u}^T\mathbf{x}_n).
    \end{split}
\end{equation}
Therefore, $\max_{\mathbf{x}\in \mathcal{C}}(\mathbf{u}^T\mathbf{x})=\max_{n}(\mathbf{u}^T\mathbf{x}_n)$.

The maximization of $\lim_{b\to0^+}bJ'(\mathbf{u},\|\boldsymbol{\eta}\|_{\infty})=L(\mathbf{u})$ is given as 
\begin{equation}
    \begin{split}
        &\max_{\|\mathbf{u}\|_{\infty}\leq 1}\left[\alpha (\mathbf{u}^T\mathbf{y}- \max_{\mathbf{x}\in \mathcal{C}}(\mathbf{u}^T\mathbf{x}))\right]\\
        &=\alpha\max_{\|\mathbf{u}\|_{\infty}\leq 1}\left[ (\mathbf{u}^T\mathbf{y}+ \min_{\mathbf{x}\in \mathcal{C}}(-\mathbf{u}^T\mathbf{x}))\right]\\
        &=\alpha\max_{\|\mathbf{u}\|_{\infty}\leq 1}\left[ \min_{\mathbf{x}\in \mathcal{C}}(\mathbf{u}^T(\mathbf{y} -\mathbf{x}))\right].
    \end{split}
\end{equation}
Von Neumann's minimax theorem states that when $X$ and $Y$ are compact and convex sets, then
\begin{equation}
    \max_{\mathbf{x}\in X}\min_{\mathbf{y}\in Y}f(\mathbf{x},\mathbf{y})=\min_{\mathbf{y}\in Y}\max_{\mathbf{x}\in X}f(\mathbf{x},\mathbf{y})
\end{equation}
if $f(\cdot,\mathbf{y}):X\to \mathbb{R}^p$ is concave for every fixed $\mathbf{y}\in Y$, and $f(\mathbf{x},\cdot):Y\to \mathbb{R}^p$ is convex for every fixed $\mathbf{x}\in X$ \cite{minimax}. Since, $\mathbf{u}^T(\mathbf{y} -\mathbf{x}_n)$ is both convex and concave for $\mathbf{u}$ and $\mathbf{x}$ when the other variable is fixed, we can apply the minimax theorem as
\begin{equation}
    \alpha\max_{\|\mathbf{u}\|_{\infty}\leq 1}\left[ \min_{\mathbf{x}\in \mathcal{C}}(\mathbf{u}^T(\mathbf{y} -\mathbf{x}))\right]=\alpha\min_{\mathbf{x}\in \mathcal{C}}\left[\max_{\|\mathbf{u}\|_{\infty}\leq 1} (\mathbf{u}^T(\mathbf{y} -\mathbf{x}))\right].
\end{equation}
Using the dual norm property~\cite{boyd2004convex}, we know that
\begin{equation}
    \max_{\|\mathbf{u}\|_\infty\leq 1}
    \mathbf{u}^T(\mathbf{y}-\mathbf{x})\leq\|\mathbf{y}-\mathbf{x}\|_1,
\end{equation}
where $\|\cdot \|_1$ denotes the L-1 norm.

Appropriate choice of $\mathbf{u}$ ($u_i=\operatorname{sign}(y_i-x_i)$) gives the $ \max_{\|\mathbf{u}\|_\infty\leq 1}
    \mathbf{u}^T(\mathbf{y}-\mathbf{x})=\|\mathbf{y}-\mathbf{x}\|_1$.

We obtain
\begin{equation}
    \max L(\mathbf{u})=\max \alpha\min_{\mathbf{x}\in \mathcal{C}} \|\mathbf{y}-\mathbf{x}\|_1.
\end{equation}
Finally, we assert that as $\alpha \to 1$, $\max\lim_{b\to0^+}J_b(\boldsymbol{\eta})=\min_{\mathbf{x}\in \mathcal{C}} \|\mathbf{y}-\mathbf{x}\|_1=d_{min,1}$, where $d_{min,1}$ represents the minimum L-1 distance between the test sample $\mathbf{y}$ and the convex hull generated by the training dataset.


\begin{IEEEbiographynophoto}{Kaan Icer} (Graduate Student Member, IEEE) received his B.S. degree in Electrical and Electronics Engineering from Boğaziçi University, Türkiye, in 2022, and his M.S. degree in Electrical Engineering from the University of Rhode Island, USA, in 2025. He is currently a Ph.D. candidate at the University of Rhode Island, where he also serves as a graduate teaching and research assistant. His research interest is statistical signal processing, with a focus on detection and estimation theory.
\end{IEEEbiographynophoto}
\begin{IEEEbiographynophoto}{Steven M. Kay} (Life Fellow, IEEE) received his Ph.D. degree from the Georgia Institute of Technology. He is with the Department of Electrical, Computer, and Biomedical Engineering, University of Rhode Island, Kingston, RI 02881 USA. The author of six textbooks on spectral estimation and statistical signal processing, he received the IEEE Signal Processing Society’s Education Award for outstanding contributions in education and in writing scholarly books and textbooks. He has been included in a list of the 250 most cited researchers in the world in engineering. He has been a Distinguished Lecturer of the IEEE Signal Processing Society. His research interests include the use of data-driven methods for the design of robust and near optimal detection, estimation, and classification algorithms. He is a Life Fellow of IEEE.
\end{IEEEbiographynophoto}
\begin{IEEEbiographynophoto}{Kaushallya Adhikari} (Senior Member, IEEE) received the M.S. and Ph.D. degrees in electrical engineering from the University of Massachusetts Dartmouth, Dartmouth, MA, USA, in 2012 and 2016, respectively. She is currently an Associate Professor of electrical engineering with the University of Rhode Island. Her research interests include signal processing, sensor array processing, and information theory.
\end{IEEEbiographynophoto}
\EOD

\end{document}